\documentclass[9pt,article,twoside]{rmaa-rho-class/rmaa-rho}
\RMxAAtemplatetype{\RMxAA} 
\begin{document}
\nolinenumbers
\vol{61}
\setcounter{page}{30}
\pages{30-36}
\thisyear{2026}
\doi{\href{https://www.astroscu.unam.mx/rmaa/RMxAA..XX-X}{https://www.astroscu.unam.mx/rmaa/RMxAA..XX-X}}

\newenvironment{Example}
{\begin{list}{}{\setlength{\leftmargin}{10pt}\setlength{\rightmargin}{10pt}}%
  \item[]\itshape}
  {\end{list}}


\title{A Radio Source Near Dyson Sphere Candidate D}

\author[1,$\dagger$]{L.~F.~ Rodriguez \orcidlink{0000-0003-2737-5681}}


\affil[1]{Universidad Nacional Autónoma de México, Instituto de Radioastronomía y Astrofísica. Antigua Carretera a Pátzcuaro 8701, Ex-Hda. San José de la Huerta, 58089, Morelia, Michoacán, México}


\leadauthor{Rodríguez}
\smalltitle{LaTex Macro RMxAA}


\corres{Luis F. Rodríguez}
\email{l.rodriguez@irya.unam.mx}

\received{April 16th, 2026}
\accepted{\today}

%
\license{Texto de la licencia aquí}

\setbool{rho-abstract}{true} 
\setbool{rho-resumen}{true} 


\begin{abstract}
From the analysis of five million stellar sources the Project Ephaistos proposed seven partial
Dyson Sphere (pDS) candidates. These sources were selected from an analysis of the Gaia, 2MASS, and WISE
catalogs as those showing optical emission with an unexpected mid-IR excess. Of these seven sources, in three of them
(Candidates A, B, and G) it has been shown that slightly offset background sources (most probably Dust-Obscured Galaxies)
are the ones producing the mid-IR emission,
ruling out the pDS interpretation. These three offset sources are also detected as radio emitters. In addition, mid-IR 
offset background sources have been found for Candidates C and D. Here we report the detection of a radio source
near the mid-IR offset source of candidate D. This source is consistent with a background radio galaxy.
We also discuss some of the characteristics of the bright radio source related
to Candidate G. At this point only Candidate F remains
as a viable Dyson sphere.
\end{abstract}

\keywords{Radio galaxies, Technosignatures}


\begin{resumen}
A partir del análisis de cinco millones de fuentes estelares, el Proyecto Ephaistos propuso siete candidatos a esferas de Dyson parciales (pDS). Estas fuentes fueron seleccionadas mediante el análisis de los catálogos Gaia, 2MASS y WISE, por presentar emisión óptica acompañada de un exceso inesperado en el infrarrojo medio. Para tres de estas fuentes (candidatas A, B y G), se ha demostrado que la emisión en el infrarrojo medio proviene de fuentes de fondo ligeramente desplazadas respecto a las posiciones estelares, muy probablemente galaxias oscurecidas por polvo (DOGs), lo que descarta la interpretación como pDS. Estas tres fuentes desplazadas también presentan emisión de radio. Además, se han identificado fuentes de fondo desplazadas, emisoras en el infrarrojo medio, en las candidatas C y D. En este trabajo presentamos la detección de una fuente de radio cercana a la fuente desplazada que emite en el infrarrojo medio asociada con la candidata D. Esta fuente es consistente con una radiogalaxia de fondo. Asimismo, discutimos algunas de las características de la brillante fuente de radio relacionada con el candidato G. En este punto solo el candidato F permanece como una esfera de Dyson viable.

\end{resumen}



\maketitle
\pagestyle{fancy}\thispagestyle{firststyle}


\section{INTRODUCTION}

With the advent of present and future powerful telescopes capable of producing sensitive sky surveys, 
the search for Dyson spheres has recently received considerable attention. As it is well known, a full monolithic spherical
structure is dynamically unstable and the search has centered around the idea of a partial
Dyson Swarm, a collection of stellar energy-harvesting satellites orbiting a star that intercepts
a significant fraction of the total luminosity of the star. In this case we expect to detect optical emission from the
star plus an infrared excess produced  by the warmed satellites. We will retain the Dyson Sphere nomenclature
since this is the way they are commonly referred to. A recent review of the topic is presented by 
\citet{Wright2020}.

Project Hephaistos is a systematic search for Dyson Spheres/Swarms in the nearby ($\lesssim$ 300 pc) Milky Way
\citep{Suazo2022, Suazo2024, Korn2026}.
This project searches in large optical and infrared catalogs for stars whose spectral energy distributions show  
stellar light plus unexpected excess mid-infrared emission, presumably from waste heat. These authors started
with an initial sample of five million stars present
in the Gaia DR3, 2MASS, and WISE catalogs. The wavelengths and angular resolutions
of these surveys are given in Table 1. After applying filters to eliminate ordinary astrophysical objects
they ended with a list of seven candidates, labeled from A to G. Particular attention was given to exclude young stellar sources
that with the presence of circumstellar disks or envelopes mimic the expected Dyson signature.

However, soon it was found that a problem with confusion was present. Critical to the classification as candidates was
the emission of the sources in the W3 (12 $\mu$m) and W4 (22 $\mu$m) filters of WISE. The angular resolution of these bands is modest
($6\rlap.{''}5$ for W3 and $12\rlap.{''}0$ for W4) increasing the possibility of confusion. 
\citet{Ren2024} found radio sources close to candidates A, B, and G, with offsets of about $4\rlap.{''}9$, $0\rlap.{''}4$, and 
$5\rlap.{''}0$, corresponding at the distances to the stars to 700, 85 and 1250 au, respectively. They proposed that dust-obscured galaxies \citep[DOGs; ][]{Dey2008, Brodwin2008} contaminate the low
angular resolution WISE W3/W4 photometry without contributing significantly to the optical emission.
\citet{Ren2026} used Gaia positions, WISE centroids, radio data, and deep optical/NIR imaging to favor strong contamination evidence for 
candidates B and C.  Finally, \citet{Zackrisson2026} obtained JWST/MIRI images that resolve Candidates D and E into an M dwarf 
plus a background galaxy separated by roughly $1{''}$. At this point only Candidate F remains as a viable Dyson Sphere.

In this paper we present archive VLA observations of Candidates D and G that in the case of the former detect the presence of a radio continuum source near  the  background galaxy reported by \citet{Zackrisson2026}. 

\begin{deluxetable}{lccc}
\tabletypesize{\small}
\tablewidth{\columnwidth}
\tablecaption{Wavelengths and Angular Resolutions of 
Optical and Infrared Surveys Used by Project Hephaistos\label{tab:resolution}}
\tablehead{
\colhead{Survey} &
\colhead{Band} &
\colhead{Wavelength} &
\colhead{Angular Resolution} \\
\colhead{} &
\colhead{} &
\colhead{($\mu$m)} &
\colhead{(arcsec)}
}
\startdata
Gaia DR3 & $G$   & 0.33--1.05 & 0.4--0.6 \\
2MASS    & $J$   & 1.25       & 2.5--3.0 \\
2MASS    & $H$   & 1.65       & 2.5--3.0 \\
2MASS    & $K_s$ & 2.16       & 2.5--3.0 \\
WISE     & W1    & 3.4        & 6.1      \\
WISE     & W2    & 4.6        & 6.4      \\
WISE     & W3    & 12         & 6.5      \\
WISE     & W4    & 22         & 12.0     
\enddata
\vskip-0.8cm
\tablecomments{The effective wavelength of the Gaia $G$
band is approximately 0.64 $\mu$m. The angular resolutions
for 2MASS and WISE correspond to the FWHM of the
point-spread function, while that for Gaia DR3
corresponds to the effective angular separation at
which two neighboring sources can be resolved.}
\end{deluxetable}

\begin{deluxetable}{lccc}
\tabletypesize{\small}
\tablewidth{\columnwidth}
\tablecaption{Bands
and angular resolutions of the observations used
by Ren et al. (2026) and Zackrisson et al. (2026).\label{tab:surveys}}
\tablehead{
\colhead{Survey} &
\colhead{Band} &
\colhead{$\lambda_{\rm eff}/\nu_{\rm c}$} &
\colhead{Angular Resolution} \\
\colhead{} &
\colhead{} &
\colhead{} &
\colhead{(arcsec)}
}
\startdata
ASKAP RACS
 & RACS-low  & 887.5 MHz  & $\sim25$ \\
 & RACS-mid  & 1367.5 MHz & $\sim10$ \\
 & RACS-high & 1655.5 MHz & $\sim10$ \\
\hline
DESI Legacy Survey
 & $g$ & 0.48 $\mu$m & 1.3 \\
 & $r$ & 0.64 $\mu$m & 1.2 \\
 & $i$ & 0.78 $\mu$m & $\sim$1.1--1.2 \\
 & $z$ & 0.92 $\mu$m & 1.1 \\
\hline
VISTA (VMC, VHS)
 & $Y$   & 1.02 $\mu$m & $\sim$0.8--1.0 \\
 & $J$   & 1.25 $\mu$m & $\sim$0.8--1.0 \\
 & $H$   & 1.65 $\mu$m & $\sim$0.8--1.0 \\
 & $K_s$ & 2.15 $\mu$m & $\sim$0.8--1.0 \\
\hline
UKIRT/WFCAM
 & $Y$ & 1.03 $\mu$m & $\sim$0.75--1.0 \\
(UKIDSS, UHS)
 & $J$ & 1.25 $\mu$m & $\sim$0.75--1.0 \\
 & $H$ & 1.63 $\mu$m & $\sim$0.75--1.0 \\
 & $K$ & 2.20 $\mu$m & $\sim$0.75--1.0 \\
\hline
JWST/MIRI
& $F560W$ & 	5.6 $\mu$m &	0.269 \\
& $F1000W$ &	10.0 $\mu$m &	0.356 \\
& $F1500W$ &	15.0 $\mu$m & 0.506 \\
\enddata
\vskip-0.8cm
\tablecomments{Adapted from Table 2 of \citet{Ren2026}..
The angular resolution corresponds to the synthesized beam for radio
observations and to the point-spread function for optical
and infrared observations.}
\end{deluxetable}

\section{OBSERVATIONS}

The Candidates D and G were
observed as part of project 24A-473 (PI: C. Tremblay) on 2024 July 19 and 23 with the VLA in B configuration.
The first epoch was used for the S-band (2.0-4.0 GHz) observations while the second was for the C-band  (4.5-6.5 GHz) observations.
On both epochs the amplitude calibrator was 0137+331 (3C48) and the gain calibrators were J2320+0513 (for Candidate G)
and J2316+0405 (for Candidate D). The continuum mode
was used, with 16 spectral channels each with 64 channels resulting in a total bandwidth of 2 GHz.
The data were edited and calibrated following
the standard procedures inside the CASA 
\citep[Common Astronomy Software Applications;][]{mcmullin2007}
package of NRAO and
the pipeline provided for VLA\footnote{https://science.nrao.edu/facilities/vla/data-processing/pipeline} observations. 
In our analysis we could not use spectral windows 0 (2051.0 MHz), 1 (2179.0 MHz), and 2 (2307.0 MHz) of the S band and
spectral window 10 (5807.0 MHz) of the C band, as a result of interference. Unfortunately, as seen from the VLA site,
both sources fall in the belt of the geostationary orbits,
where interference is more probable.
To improve the signal-to-noise ratio of the images, we concatenated the remaining visibilities
of the 28 S and C-band spectral windows, resulting in an effective bandwidth of
3.5 GHz centered at an average frequency of 4.42 GHz. These values take into account the lack of the spectral windows lost to interference.

\section{RADIO RESULTS}

\subsection{Candidate D}

An image made using a robust weighting (Briggs 1995) of 0 is shown in Figure 1. 
This weighting is selected
to optimize the compromise between angular resolution and sensitivity.
Given the small flux density of the source no self-calibration was possible. 
There is clearly a radio source close to Candidate D.
The parameters of the source, derived using  the task \sl imfit \rm
of CASA, are given in Table 1.  The upper limit to the angular size of the source was estimated using \citep{1997PASP..109..166C}:

$$\rm \theta_S \leq \theta_B/\sqrt{SNR},  \eqno{(2)}$$

\noindent where $\theta_B$ is the mean geometric angular size of the synthesized beam, $\theta_S$ is the mean geometric
angular size of the source, and $SNR$ is the signal to noise ratio of the detection. The Gaia DR3 position was precessed to 
2024.555, the mean epoch of the two VLA sessions, obtaining
$RA(J2000) = 23^h~27^m~52\rlap.^s277; DEC(J2000) = +05^\circ~06'~25\rlap.{''}96$. The offset between the VLA and the Gaia DR3 positions
is $\Delta \theta = 0\rlap.{''}78 \pm 0\rlap.{''}06$, a 13$\sigma$ result that clearly indicates they do not coincide.
We also compare the VLA position with the JWST position obtained from averaging the position of the 
F560W and  F1000W filters \citep{Zackrisson2026}, namely 
$RA(J2000) = 23^h~27^m~51\rlap.^s321; DEC(J2000) = +05^\circ~06'~26\rlap.{''}86$. Interestingly, 
the offset between the VLA and the JWST positions
is $\Delta \theta = 0\rlap.{''}50 \pm 0\rlap.{''}09$, a 6$\sigma$ result that suggests they do not exactly coincide. 
The error in these offsets is practically all due to the VLA position, since the errors of the Gaia DR3 
and JWST positions are very small, of order one mas.

        \begin{figure}[ht]
            \centering
            \hskip-11.0cm
            \vskip-2.5cm
            \includegraphics[width=1.0\columnwidth]{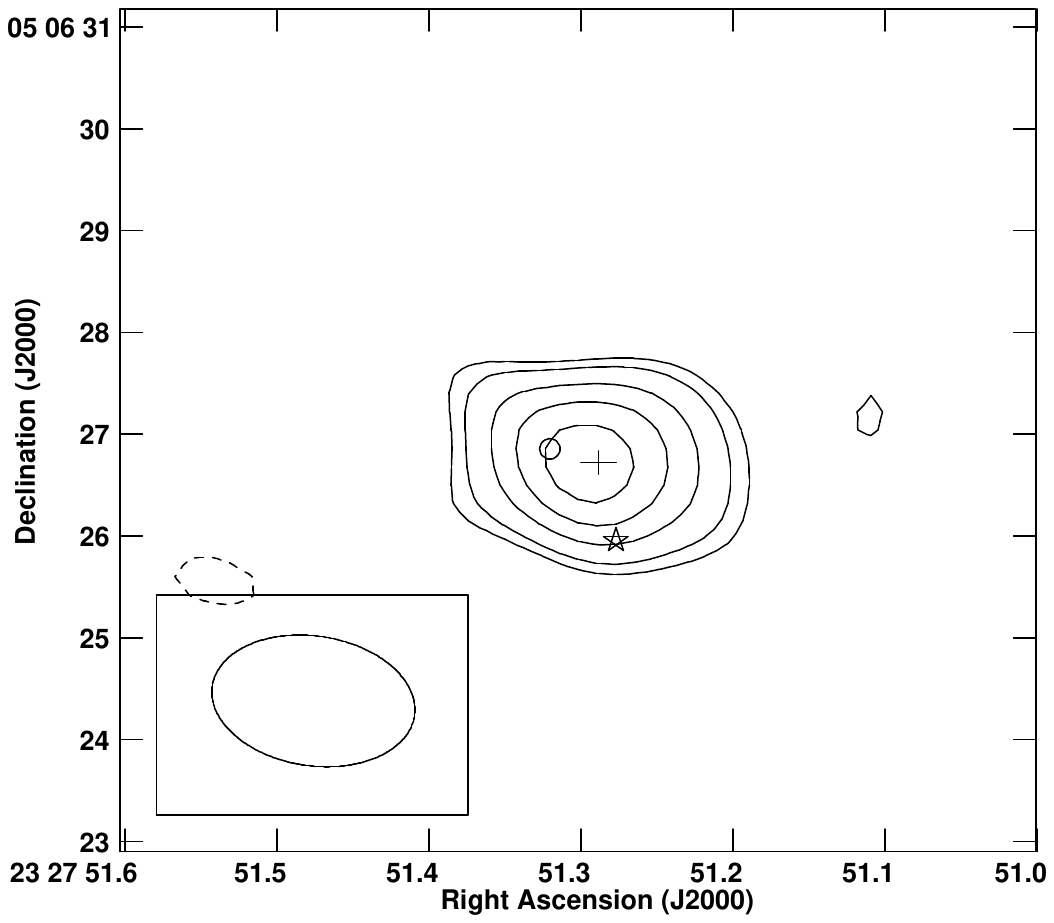}
            \vskip-2.5cm
            \caption{VLA contour 4.42 GHz image of the Candidate D region.         
            Contours are -4, -3, 3, 4, 6, 8, and 10 times  
      12 $\mu$Jy beam$^{-1}$,  
      the rms noise in this region of the image.
      The synthesized beam ($2\rlap.{''}01 \times 1\rlap.{''}27; +82^\circ$)
      is shown in the bottom left corner.
      The cross marks the VLA centroid of the radio source, the circle the mid-IR JWST position and the star the 
      optical Gaia DR3 position of Candidate D,
      precessed as described in the text.
      }
            \label{fig:figure1}
        \end{figure}
     
     \begin{figure}[ht]
            \centering
           \vskip-2.5cm  
            \hskip-1.0cm
            \includegraphics[width=1.0\columnwidth]{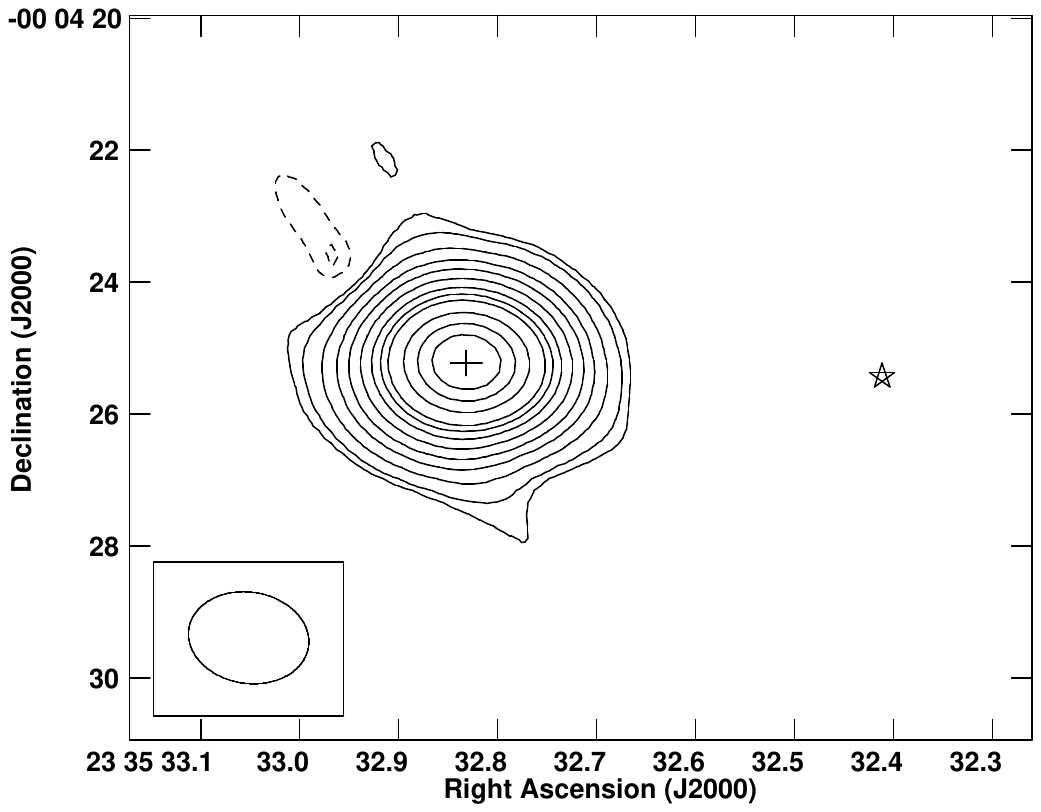}
            \hskip-8.0cm
            \vskip-2.8cm
                 \caption{VLA contour 4.42 GHz image of the Candidate G region.         
            Contours are -4, -3, 3,  6, 15, 30, 50, 80, 120, 160, 200, 300, 400 and 500 times  
      35 $\mu$Jy beam$^{-1}$,  
      the rms noise in the vicinity of the radio source. 
      The synthesized beam ($1\rlap.{''}83 \times 1\rlap.{''}38; +81^\circ$)
      is shown in the bottom left corner.
      The cross marks the VLA centroid of the radio source and the star the 
      optical Gaia DR3 position of Candidate G,
      precessed as described in the text.
      }
            \label{fig:figure2}
        \end{figure}

Is the apparent offset between the VLA and the JWST positions significant? In principle radio and mid-IR centroids of
galaxies are not required to exactly coincide. Radio emission can be dominated by an AGN core, while mid-IR emission can trace warm dust heated by star formation outside the center of the galaxy. Alternatively, the radio emission could be coming from a one-sided kpc jet and
the mid-IR from a starburst at the center of the galaxy. Thus an offset larger than the derived error does not necessarily imply that the radio and mid-IR sources come from different objects.

What is the physical size of this angular separation if both the VLA and JWST sources were located at 
$z \simeq 0.9$ \citep{Zackrisson2026}?
Using the
Javascript calculator from \citet{2006PASP..118.1711W} and
assuming a flat Planck $\Lambda$CDM cosmology with
$\rm H_0 = 67.4\,\mathrm{km\,s^{-1}\,Mpc^{-1}}$,
$\Omega_m = 0.315$, and
$\Omega_\Lambda = 0.685$ \citep{2020A&A...641A...6P}, 
we find that for candidate D, 
with $z \simeq 0.9$, the angular size distance is $D_A$ =
1655 Mpc and the luminosity distance is $D_L$ = 5976 Mpc. The proper size of the possible separation
of $ \Delta \theta\sim 0\rlap.{''}5 = 2.4 \times 10^{-6}$ rad is given by $l = D_A \Delta \theta =$ 4.0 kpc.
Then, the radio and mid-IR components could be inside the same galaxy.
The upper limit to the angular size of the radio emission (see Table 1) is equivalent to 1.8 kpc,
indicating that the radio emission originates in a region smaller than a typical galaxy (taken to have a diameter of tens of kpc).
A high angular resolution study of the radio source is needed to advance in this issue.

To estimate the spectral index of the source we made images at S and C bands, centered at 3.19 and 5.48 GHz, 
obtaining flux densities of 208$\pm$24 and 157$\pm$26 $\mu$Jy, respectively.
A value of $\alpha = -0.5 \pm 0.4$ is obtained (with the convention of $S_\nu \propto \nu^{\alpha}$).
This determination has modest signal-to-noise ratio but is consistent with 
typical values of optically-thin synchrotron, supporting the interpretation of the source as a background radio galaxy.

For the purpose of comparison we estimate the monochromatic radio luminosity of the galaxy at 5 GHz, which is given by

\begin{equation}
L_{5GHz} = 1.20 \times 10^{24}  D_L^2 S_\nu
(1+z)^{-(1+\alpha)}
\left(\frac{5.0}{\nu_{\rm obs}}\right)^\alpha,
\end{equation}

\noindent where $D_L$ is the luminosity distance in Mpc, $S_\nu$ is the measured flux density in mJy and $\nu$ is the observing frequency in GHz.
The monochromatic radio luminosity is given in erg s$^{-1}$ Hz$^{-1}$. 
For the parameters of the radio source we obtain $L_{5GHz} = 5.1 \times 10^{30}~erg ~s^{-1} ~Hz^{-1}$. 
\citet{1999AJ....118.1169X} found that the radio luminosity of active galactic nuclei at 5 GHz spans a
range of 10 orders of magnitude, from 10$^{26}$  to 10$^{35}$
erg s$^{-1}$ Hz$^{-1}$.  The source discussed here falls near the logarithmic mean of this range.

Finally, we removed the fitted Gaussian ellipsoid to the image shown in Figure 1 to obtain an upper limit to the
radio emission from the star. A 3-$\sigma$ upper limit of 41 $\mu$Jy was obtained.

       \begin{table*}[hb]
            \RaggedRight
            \caption{Parameters of the Radio Sources at 4.42 GHz}
            \label{tab:pwtable}
\begin{tabular}{ccccccc}
                    \toprule
                    \scriptsize
\textbf{}  & \textbf{RA (J2000)} & \textbf{Dec (J2000)} & \textbf{$S_\nu$ } & \textbf{Angular} & \textbf{$L_{5~GHz}$} & \textbf{Upper Limit}  \\ 
\textbf{Source}  & \textbf{($^h~ ^m~ ^s$)} & \textbf{($^\circ$ ' {''})} & \textbf{($\mu$Jy)} & \textbf{Size ({''})}& \textbf{($erg~s^{-1}~Hz^{-1}$)} 
& \textbf{for Star($\mu$Jy)}  \\
                    \midrule

Candidate D &23 27 51.289±0.006& +05 06 26.72±0.06 & 175± 21 &$\leq$0.23 & 5.1$\times10^{30}$ & $\leq$41 \\
Candidate G&23 35 32.846±0.001  &$-$00 04 25.21±0.01 & 22840±210 &0.5$\pm$0.1 & 1.1$\times10^{32}$ & $\leq$51 \\     
                \bottomrule
                \end{tabular}    
            \tabletext{Notes: The upper limits at the stellar position are at the 3-$\sigma$ level.}            
                                    
        \end{table*}

\subsection{Candidate G}

The image obtained for this source is shown in Figure 2, using the same approach that for Candidate D, except that in this
case it was possible to self-calibrate the image in phase and amplitude.
The bright radio source present in the region has been studied in detail by \citet{Ren2024} and \citet{Ren2025}.
In the first paper these authors identify a radio source about 5{''} to the east of Candidate G in several radio surveys:
VLASS, RACS, FIRST, NVSS and TGSS. The radio source has been named VLASS J233532.86$-$000424.9, 
from its VLASS position. They also derive a steep spectral index with a best fit 
of $\alpha$ = $-$0.53$\pm$0.02
(with the convention of $S_\nu \propto \nu^{\alpha}$),
noting that this value is typical of synchrotron emission from a radio-loud AGN with extended jets.

     \begin{figure}[ht]
            \centering
            \vskip-1.6cm
             \hskip-0.0cm
            \includegraphics[width=1.0\columnwidth]{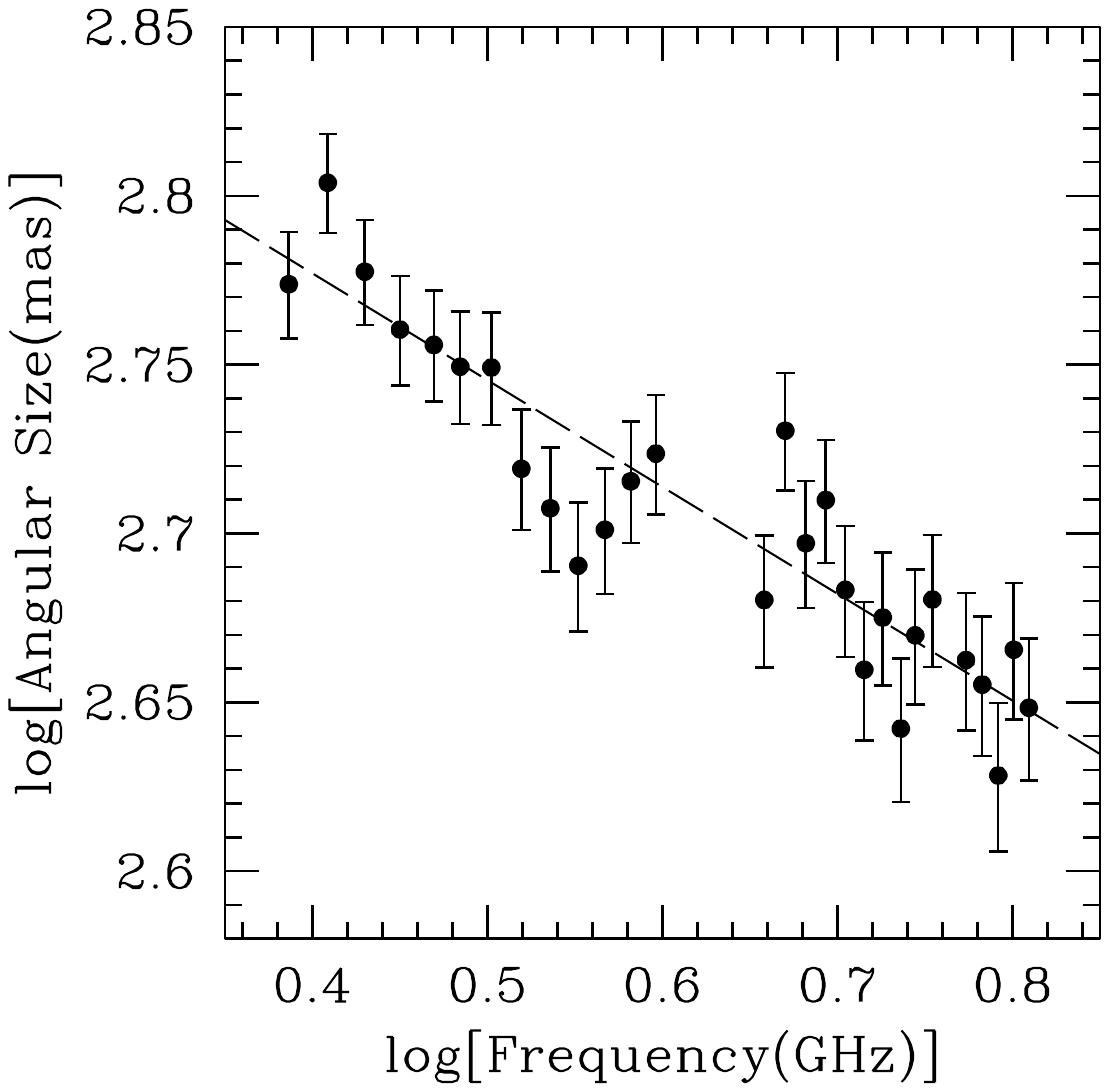}
            \hskip-8.0cm
            \vskip-2.1cm            
             \caption{Angular size of the major axis of VLASS J233532.86$-$000424.9
             as a function of frequency.
             The dashed line is the least-squares fit described in the text.}
            \label{fig:figure3}
        \end{figure}

In the second paper, they present high angular resolution 
e-MERLIN and EVN radio observations that resolve the source into three compact components 
that extend about $1\rlap.{''}3$ in the NW-SE direction, along a position angle of 141$^\circ$.
The source shows the typical characteristics of a radio-loud AGN. 

For candidate G, 
with $z \simeq 0.4$ \citep{Zackrisson2026}, the angular size distance is $D_A$ =
1146 Mpc and the luminosity distance is $D_L$ = 2246 Mpc. The separation of the lobes then corresponds to a
physical dimension of 5.6 kpc, implying that we are observing a system of kpc jets
\citep{1984ARA&A..22..319B} contained within its galaxy.

We made individual 64-channel spectra of each spectral window to search for narrow features. As expected, none were detected.

We least-squares fitted the major angular size and the flux density of the source as a
function of frequency $\nu$ (spectral window) in the (u,v) plane using the CASA task \sl uvmodelfit. \rm
For these fits we assumed a constant position angle of 141$^\circ$ and that the source was angularly unresolved in the perpendicular
dimension.
The major angular size is well fitted by a single power-law of the form

\begin{equation}
(\theta_\nu  /mas) = \theta_0 (\nu/GHz)^\alpha,
\end{equation}

\noindent as can be seen in Figure 3. In this fit $\theta_0$ is the angular size at 1 GHz in mas 
and $\alpha$ is the spectral index. The values of these parameters from the fit are
$\theta_0$ = 790$\pm$35 mas and $\alpha$ = $-$0.32$\pm$0.03.
This behavior is most probably due to the fact that while the core of the triple
source has a flat spectral index, the lobes have a negative spectral index  \citep{Ren2025}. As we go to higher frequencies
the contribution of the lobes becomes smaller and the over-all deconvolved size appears to become smaller.

     \begin{figure}[ht]
            \centering
            \vskip-1.7cm
            \hskip-0.0cm
            \includegraphics[width=1.0\columnwidth]{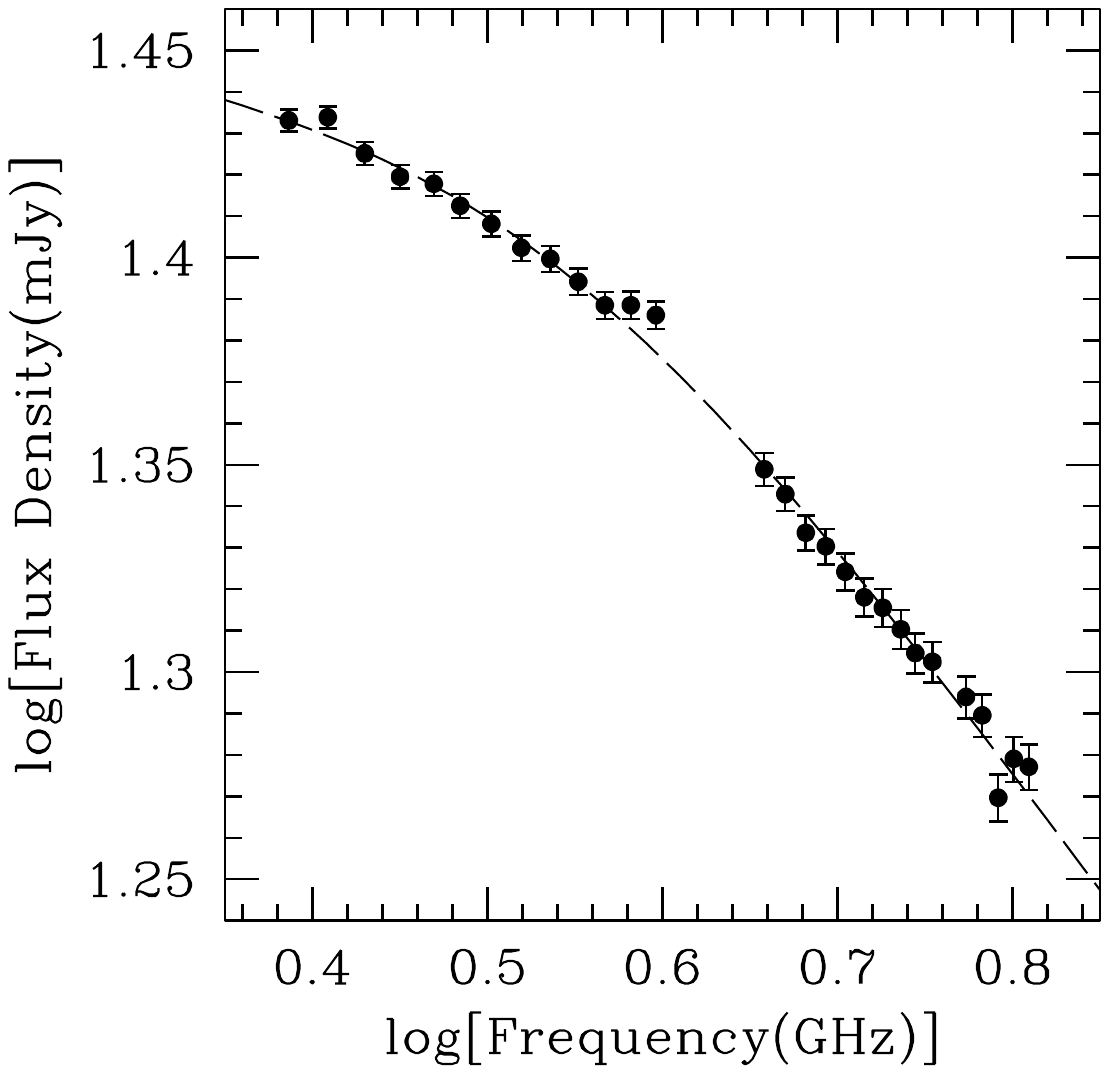}
            \hskip-8.0cm
            \vskip-2.5cm
             \caption{Flux density of  VLASS J233532.86$-$000424.9
             as a function of frequency.
             The dashed line is the least-squares fit to the broken power law described in the text.      }
            \label{fig:figure4}
        \end{figure}

In contrast, the flux density as a function of frequency shows in the log-log plane a broken power-law (Figure 4).
We fitted these data with a function of the type \citep{Granot2002, Ravasio2019}:

\begin{equation}
S_\nu = A\,\nu^\alpha
\left[1+\left(\frac{\nu}{\nu_b}\right)^k\right]^{-0.5/k},
\end{equation}

\noindent where \(A\) is the normalization factor in mJy, \(\alpha\) is the low-frequency spectral index, \(\nu_b\) is the break frequency
in GHz, and \(k\) controls the sharpness of the break. The high-frequency spectral index is \(\alpha-0.5\), as expected for a break produced by the ageing of the high energy electrons due to inverse Compton scattering \citep{Kardashev1962, Pacholczyk1970}.
The fit gives $A$ = 29.54$\pm$1.34 mJy, $\alpha$ = $-$0.08$\pm$0.05, $\nu_b$ = 3.48$\pm$0.35 GHz, and
$k$ = 5.11$\pm$0.76. We then expect that at low frequencies the spectrum will be nearly flat and at high frequencies will drop as
$\propto \nu^{-0.6}$.

The monochromatic radio luminosity of this source at 5 GHz will be given by

\begin{equation}
L_{5\,{\rm GHz}} =
1.20\times10^{24}
D_L^2
S_{\nu_{\rm obs}}
\left(\frac{1}{1+z}\right),
\end{equation}

\noindent where $D_L$ is the luminosity distance in Mpc, $S_{\nu_{\rm obs}}$ is the 
measured flux density in mJy at 
$\nu_{\rm obs}$
and $\nu_{\rm obs} = {5.0}/(1+z)$, given in GHz.
The monochromatic radio luminosity is given in erg s$^{-1}$ Hz$^{-1}$. 
For this radio source we obtain $L_{5GHz} = 1.1 \times 10^{32}~erg ~s^{-1} ~Hz^{-1}$
about 20 times larger than the radio luminosity of the source related to Component D.
This luminosity places VLASS J233532.86$-$000424.9 in the upper half of the 
range of the radio luminosity of active galactic nuclei at 5 GHz discussed above.

A 3-$\sigma$ upper limit of 51 $\mu$Jy was obtained at the position of the star. This upper limit is a factor of $\sim$3 smaller that that reported by 
\citet{Ren2025} at 5 GHz (165 $\mu$Jy).

\section{Conclusions}

In this paper we present VLA radio observations toward the Ephaistos project Dyson sphere candidates D and G.

For candidate D we detect a radio source clearly displaced from the optical source and with the
characteristics of the central regions of a radio galaxy. This source could be slightly displaced from the mid-IR source detected
with the JWST. We set a stringent upper limit to the radio emission at the optical position.

Candidate G has been studied in detail by \citet{Ren2024} and \citet{Ren2025}.
We discuss the behavior of the angular size and flux density of the radio source as a function of frequency.
The spectrum of emission implies a broken power law behavior suggestive of kinetic energy loss in the high energy electrons possibly caused
by inverse Compton scattering. Here we also set a stringent upper limit to the radio emission at the optical position.

At this point only Candidate F remains
as a viable Dyson sphere.

\renewcommand{\refname}{REFERENCES}
\bibliography{reference-file.bib} 



\section{ACKNOWLEDGEMENTS}

I thank an anonymous reviewer for comments that made the paper more clear. This research has made use of the
SIMBAD database, operated at CDS, Strasbourg, France.
L.F.R. acknowledges the financial support from grant
CBF-2025-I-2471 of SECIHTI, México. 


\end{document}